# Small-Scale Magnetic Flux Ropes Near Earth with Hybrid Simulations: 2. Magnetospheric Impact

Xiaolei Li[1], Ying-Dong Jia[2], Xueyi Wang[3], Kun Zhang[4], C. P. Wang[5], Jessie Cai[6], Hanying Wei[2], Yu Lin[1], Sheng Tian[5]

1 Physics Department, Auburn University, Auburn, AL, 36832, USA

2 Department of Earth, Planetary, and Space Sciences, University of California, Los Angeles, CA, 90095, USA

3 Space Science Institute, 1540 30th Street, RL2, Boulder, CO 80301, USA

4 Physical Sciences Department, Embry-Riddle Aeronautical University, Daytona Beach, FL, 32114, USA

5 Department of Atmospheric & Oceanic Sciences, University of California, Los Angeles, CA, 90095, USA

6 Harvard Westlake High School, 3700 Coldwater Canyon Ave, Studio City, CA 91604

Corresponding author: Xiaolei Li (xzl0125@auburn.edu)

## Key Points:

- The azimuthal field in small-scale flux ropes helps preserve axial flux during magnetosheath transit
- Small-scale flux ropes alone do not significantly change the bow shock and magnetopause standoff distances
- Small-scale flux ropes produce distinctive high-latitude responses, including cusp outflow and characteristic particle precipitation patterns

## Abstract

Small-scale magnetic flux ropes (SFRs) are ubiquitous in the solar wind and frequently impinge on Earth’s magnetosphere, yet their mesoscale geoeffects remain underexplored. Using global hybrid simulations of Lundquist-type SFRs and comparative solar-wind drivers, we quantify how the azimuthal field $B_\varphi$ alters SFR survival and magnetospheric impacts. When the dynamic pressure remains approximately constant, SFRs do not produce significant changes in the bow-shock or magnetopause standoff distances. Although SFRs have limited impact on global boundaries, they drive localized, distinctive high-latitude responses at the magnetosphere: enhanced cusp outflow and characteristic particle precipitation patterns that differ from canonical steady-IMF cases. The findings motivate multi-point upstream monitoring, 3D reconstruction, and polar diagnostics to capture 3D-structure-specific impacts in space-weather operations.

## Plain Language Summary

Small magnetic structures called flux ropes are common in the solar wind and often hit Earth’s magnetic shield, but their effects are not well understood. Using computer simulations, we studied how these structures move through near-Earth space and how their internal magnetic fields affect their evolution. We find that when the solar wind dynamic pressure stays about the same, flux ropes do not significantly move Earth’s bow shock or magnetopause. Instead, their effects are mainly local, especially at high-latitude regions, producing enhanced particle outflows and distinctive precipitation patterns that differ from typical steady solar-wind conditions. These results highlight the need for multiple upstream spacecraft and polar observations to better capture how the 3D structure of solar-wind disturbances impacts space weather.

## 1 Introduction

Magnetic flux ropes are a subset of magnetic flux tubes (FTs; e.g. Kacem et al. 2018) characterized by coherent helical magnetic fields with both axial and azimuthal components. Small-scale magnetic flux ropes (SFRs; Moldwin et al. 1995), with diameters ranging from a few to $10^3$ Earth radii ($R_E$; Moldwin et al. 2000; Chen & Hu 2020), are prevalent structures in the solar wind. They are termed “small-scale” because they are orders of magnitude smaller than their larger counterparts, interplanetary coronal mass ejections (ICMEs), yet they remain larger than kinetic scales and are therefore often classified as mesoscale solar-wind structures (Viall et al. 2021).

Recent surveys indicate that SFRs occupy a substantial fraction of solar-wind intervals (Q. Hu et al. 2018; Farooki et al. 2024a), implying that they frequently encounter Earth’s bow shock and magnetosphere. Because SFRs contain strong spatial gradients, curved magnetic fields, and internally varying magnetic orientations, their interaction with the magnetosphere can differ significantly from that driven by uniform interplanetary magnetic field (IMF) conditions.

Understanding SFR-magnetosphere coupling is therefore important for determining how mesoscale solar-wind structures modify reconnection, plasma transport, and magnetospheric dynamics. Recent studies demonstrate growing interest in both solar-wind SFRs (Bendt & Chapman, 2026) and their coupling to the magnetosphere (e.g., Harvey et al. 2025). More generally, SFR-magnetopause interactions depend on coupled geometric parameters, including chirality and axial-field orientation, which together determine the magnetic-field orientation delivered to the magnetopause. Park et al. (2018) examined four idealized orientations with global magnetohydrodynamics (MHD) simulations and showed that their distinct dawn-dusk and north-south profiles reorganized both dayside and tail reconnection, with the case maintaining a southward axial field producing the strongest overall magnetospheric response. These results demonstrate that SFRs can drive system-level magnetosphere-ionosphere responses and motivate focused studies that resolve the detailed interaction process underlying those global responses.

Hybrid-PIC simulations, which treat ions kinetically with the particle-in-cell (PIC) method and electrons as a fluid, have become important tools for studying ion-scale and mesoscale geospace dynamics (e.g. Blanco-Cano et al. 2009). By allowing ions to undergo finite-gyroradius motion while retaining a global magnetospheric context, hybrid models capture ion-kinetic effects that are not resolved in fluid descriptions (e.g. Winske et al. 2003; Lin & Wang, 2005). This capability is particularly useful for investigating SFR interactions with planetary bow shocks and magnetopauses, where kinetic ion reflection, localized reconnection, and mesoscale flux-rope deformation can occur simultaneously.

As an initial global investigation of SFR-magnetosphere coupling that resolves both mesoscale and ion-kinetic scale behaviors, Li et al. (2025a) adopted a deliberately simple and symmetric configuration: a linearly force-free SFR with a radius of 4 $R_E$ and a centered encounter in which the SFR axis and the terrestrial dipole were parallel. This idealized geometry allowed the kinetic signatures of the interaction to be isolated from additional complications associated with axis orientation and impact location. Observed SFRs, however, are often oriented more in the ecliptic plane (e.g., Chen & Hu 2020; Farooki et al. 2024b). Within the selected configuration, Li et al. (2025a) found foreshock-like reflected ions, compression of the SFR aspect ratio, and signatures consistent with magnetic reconnection, including enhanced parallel temperature $T_{//}$ at the SFR surface. A companion study (Jia et al. 2026) further demonstrated that reconnection at the SFR occurs both in the magnetosheath and at the magnetopause. Together, these studies showed that surface reconnection can seed secondary flux ropes that grow to $R_E$-scale sizes, encircle the parent SFR, propagate away from the subsolar region, and eventually split the SFR into northern and southern segments that advect downstream around the magnetosphere.

These results established the basic interaction sequence between an SFR and the terrestrial magnetosphere. However, an important question remains unresolved: which aspects of the interaction are caused specifically by the coherent helical magnetic topology of the SFR, and which arise more generally from the passage of a finite-size magnetic structure? This distinction is important for both physical interpretation and space-weather modeling. Observational and modeling studies suggest that many SFRs near Earth are generated in the solar wind (Q. Hu et al. 2018; Manchester et al. 2025). Consequently, their arrival cannot be anticipated from solar observatories and instead requires in situ monitoring, typically by solar-wind monitors near Lagrangian L1. Large-scale solar-wind structures, with sizes of thousands of $R_E$, are often represented at model boundaries as 1D planar drivers derived from single-point measurements (e.g., Manchester et al. 2004; Ridley et al. 2006). For mesoscale structures, including SFRs, the spatial gradients can be comparable to the size of the magnetosphere and should therefore be represented as fully 3D inputs. Determining when such 3D descriptions are necessary is a timely question as multi-spacecraft monitoring near L1 becomes available, and 3D reconstructions become increasingly feasible (e.g. Chen & Hu 2022; Farooki et al. 2024b).

A useful foundation for interpreting these controlled simulations is the well-established dependence of solar-wind-magnetosphere coupling on IMF orientation. The magnetized solar wind is a primary driver of space weather, and beyond changes in dynamic pressure, the IMF orientation strongly regulates magnetospheric dynamics. This orientation is commonly expressed using the IMF clock angle, $\theta_{CA}$, defined by projecting the IMF onto the plane perpendicular to the sun-Earth line (the Geocentric Solar Magnetospheric/GSM $y$-$z$ plane), and measuring the angle from GSM $+z$ toward $+y$ (e.g. Sonnerup 1974; Kan & Lee 1979; Yuan et al. 2024).

Under northward IMF ($B \approx B_z$, $\theta_{CA} \approx 0°$) conditions, reconnection preferentially occurs at high latitudes (e. g. Lavraud, 2006), producing flux transfer events (FTEs) tailward of the cusps and near the terminator (Berchem et al. 1995; Kawano and Russell, 1997). Simultaneously, subsolar FTEs tend to remain ion-scale (Eastwood et al. 2016), and the magnetotail typically becomes closed and thick (Song et al. 1999; Cai et al. 2015).

Southward IMF conditions ($\theta_{CA} \approx 180°$) drive strong dayside reconnection and global magnetospheric convection (Dungey, 1961; Lavraud et al. 2006). Southward IMF coupling has been extensively studied because of its importance for geomagnetic storms and substorms (e.g. Baker 2004; Buzulukova & Tsurutani 2022; Chu et al. 2025). North-south IMF turnings can initiate substorms (e.g. Zheng Y. et al. 2005; S. Lu et al. 2015. J. Lu et al. 2019; Runov et al., 2021; Samsonov et al. 2024), while sustained southward fields and dynamic-pressure enhancements in ICMEs are major drivers of geomagnetic storms (Gosling et al. 1990; Gonzalez, W.D. et al. 1999; Nitta et al. 2021).

Dawn-dusk IMF conditions ($B \approx \pm B_y$, $\theta_{CA} \approx 90°$ or $270°$) produce more complex coupling geometries. Under such conditions, low- and high-latitude reconnection may occur simultaneously, generating latitudinally separated or bifurcated aurora features (Sandholt et al. 2001; Massetti, 2005). However, the sign of $B_z$ can remain important even when its magnitude is small, modulating phenomena such as “Transpolar arc” auroras (Fear & Milan, 2012; Y. Wang et al. 2025). These well-established IMF-orientation effects provide a framework for interpreting the spatially varying clock angles embedded within a helical SFR.

To evaluate the role of the helical magnetic field component of an SFR in the evolution and its coupling with the magnetosphere, in this study we compare an SFR with other types of inflow conditions, including FTs of the same size but only the axial magnetic field component, and a 1D planar driver. Section 2 summarizes the simulation model and introduces three additional comparative cases. Section 3 presents model results, and Section 4 summarizes and concludes this study.

## 2 The Hybrid Model

This study builds on the companion paper by Jia et al. (2026) and employs the same hybrid code, the AuburN Global hybrId CodE in 3D (ANGIE3D; Lin et al. 2014), to investigate how SFRs interact with the magnetosphere. The simulation domain is Cartesian, covering $-30 < x < 40$, $-30 < y < 30$, and $-30 < z < 30$ $R_E$, with a spatial resolution of ~ 0.1 $R_E$. Following Jia et al. (2026), the ion inertial length, $d_i$, is scaled such that $d_i' = 7.5\ d_i$, and each grid cell spans approximately $2d_i'$.

Additional model details and parameters are provided in Table 1 by Jia et al. (2026). In the present study, Case 1 reproduces the companion paper configuration with one modification: the solar-wind inflow boundary is moved further upstream to $x = 40\ R_E$, allowing the SFR to evolve freely in the solar wind before encountering the bow shock. To isolate the role of SFR magnetic topology and assess how different representations of mesoscale solar-wind structures affect the magnetospheric response, we introduce three additional cases. The initial conditions of the four cases are described below:

1) Case 1 reproduces the SFR configuration used by Li et al (2025a). Inside the rope, we prescribe a linearly force-free solution of magnetic field $\mathbf{B}_{SFR}$ (Lundquist 1950), embedded in a uniform background IMF, $\mathbf{B}_{sw}$:

$$B_{SFR,r'} = 0, B_{SFR,\varphi'} = B_0 J_1(\alpha_0 r'),\ B_{SFR,z} = B_0 J_0(\alpha_0 r'), \text{ when } r' \le 1;$$

$$\mathbf{B} = \mathbf{B}_{sw} \text{ when } r' > 1 \qquad (1)$$

Here, $(r', \varphi', z)$ is the SFR-centered local cylindrical system, with $r' = \frac{\sqrt{(x-x_0)^2+y^2}}{R_0}$, where the SFR radius is $R_0 = 4\ R_E$. Following notations of the companion paper, $\mathbf{B}_{sw} = (0, 0, 10)$ nT, $B_0 = -15$ nT, $\alpha_0 = 2.405$ (the first 0 of $J_0$), and $x_0 = 40\ R_E + R_0$ is the initial SFR center in the simulation coordinate. Functions $J_0$ and $J_1$ are the $0^{th}$ and $1^{st}$-order cylindrical Bessel functions of the first kind, respectively. Thermal pressure is prescribed as

$$p_{SFR} = p_{sw} + \frac{B^2}{2\mu_0}, \text{ when } r' \le 1; p = p_{sw}, \text{ when } r' > 1. \qquad (2)$$

2) Case 2 prescribes a non-helical FT of the same size to isolate the effect of the coherent azimuthal field, with the $B_{\varphi'}$ component removed:

$$B_{FT,r'} = B_{FT,\varphi'} = 0,\ B_{FT,z} = B_0 J_0(\alpha_0 r'), \text{ when } r' \le 1; \mathbf{B} = \mathbf{B}_{sw}, \text{ when } r' > 1; \qquad (3)$$

The pressure profile is prescribed using Eqn. (2), as in Case 1, but the value differs wherever $B$ differs between the two cases.

3) Case 3 uses the same magnetic-field configuration as Case 1 but reduces the total pressure in the SFR to suppress free expansion (see discussion by Jia et al. 2021; 2024b). Although the internal SFR field is force-free, embedding the SFR in a finite background field introduces a surface-current layer and associated force imbalance at the boundary, which can drive expansion and relaxation during propagation; Case 3 is included to suppress this effect by introducing an inward pressure-gradient force at the surface. Specifically, eqn. (1) is retained for magnetic field, while the thermal pressure is initialized uniformly to $p = p_{sw}$ throughout the entire domain. This case tests whether the magnetospheric response is controlled primarily by the SFR’s helical magnetic topology or by pressure-driven expansion during its propagation.

4) Case 4 represents the type of 1D upstream driving that would be inferred from a single-spacecraft SFR crossing. Accordingly, with $\mathbf{B}_{SFR}$ prescribed by Eq. (1), the upstream boundary condition is imposed as: $\mathbf{B}(t, x = 40\ R_E) = \mathbf{B}_{SFR}(x' = \frac{u_{sw}t - R_0}{R_0}, y' = 0, z = 0)$, with $p = p_{sw}$, uniformly across all $y$ and $z$ at the upstream boundary. Because the boundary values are extracted along $y' = 0$ in the SFR local coordinate system, the imposed magnetic field satisfies $B_x = 0$ at the upstream boundary, maintaining $\nabla \cdot \mathbf{B} = 0$. This setup introduces two tangential discontinuities (TDs; e.g. Burlaga et al., 1977; Feng et al. 2007; Jia et al. 2007) with a steadily rotating IMF between them. The rotating field also carries a spatially varying magnetic pressure and evolves dynamically before reaching the bow shock, increasing the complexity of the upstream driver. Case 4 is therefore used as a comparison case to evaluate how a single-spacecraft, planar-boundary representation differs from a fully 3D SFR.

For all cases, upstream solar-wind parameters are: $n_{sw} = 5\ \mathrm{cm}^{-3}$, $\mathbf{u}_{sw} = (-500, 0, 0)\ \mathrm{km\ s}^{-1}$, $T_i = T_e = 10^5$ K, with electrons treated as isothermal. Typical magnetosheath parameters are: Alfvén speed ~ 240 $\mathrm{km\ s}^{-1}$, ion inertial length $d_i \sim 50$ km, and plasma $\beta \sim 1$.

## 3. Model Results

Across all four cases, the structures traverse the dayside magnetosphere in ~1 hr, following a sequence consistent with Case-1 dynamics shown in Movie S1 of Li et al. (2025a, Supporting Information). The magnetic reconnection processes that dominate the interaction and control the large-scale evolution are analyzed in the companion paper (Jia et al. 2026), which divides the evolution into three stages: Stage I ($t$ = 27.6 - 30.5 min), magnetosheath transit; Stage II ($t$ = 30.5 - 33.8 min), magnetopause reconnection; Stage III ($t > 33.8$ min), poleward/downstream advection after breakup.

### 3.1 Role of the SFR’s Coherent $B_\varphi$

Fig. 1 compares the evolution of axial $B_z$ flux calculated at the $z = 0$ plane, as enclosed by the FT as it propagates through the magnetosheath in Cases 1 & 2. As expected, the presence of $B_\varphi$ in Case 1 helps preserve the axial flux: by $t = 30.5$ min, when the SFR reaches the magnetopause, Case 1 retains ~50% of its initial $B_z$ flux, whereas Case 2 ($B_\varphi = 0$) retains only 20%. This contrast demonstrates that the helical component adds magnetic tension and extra flux, slowing axial-flux loss during propagation in the magnetosheath.

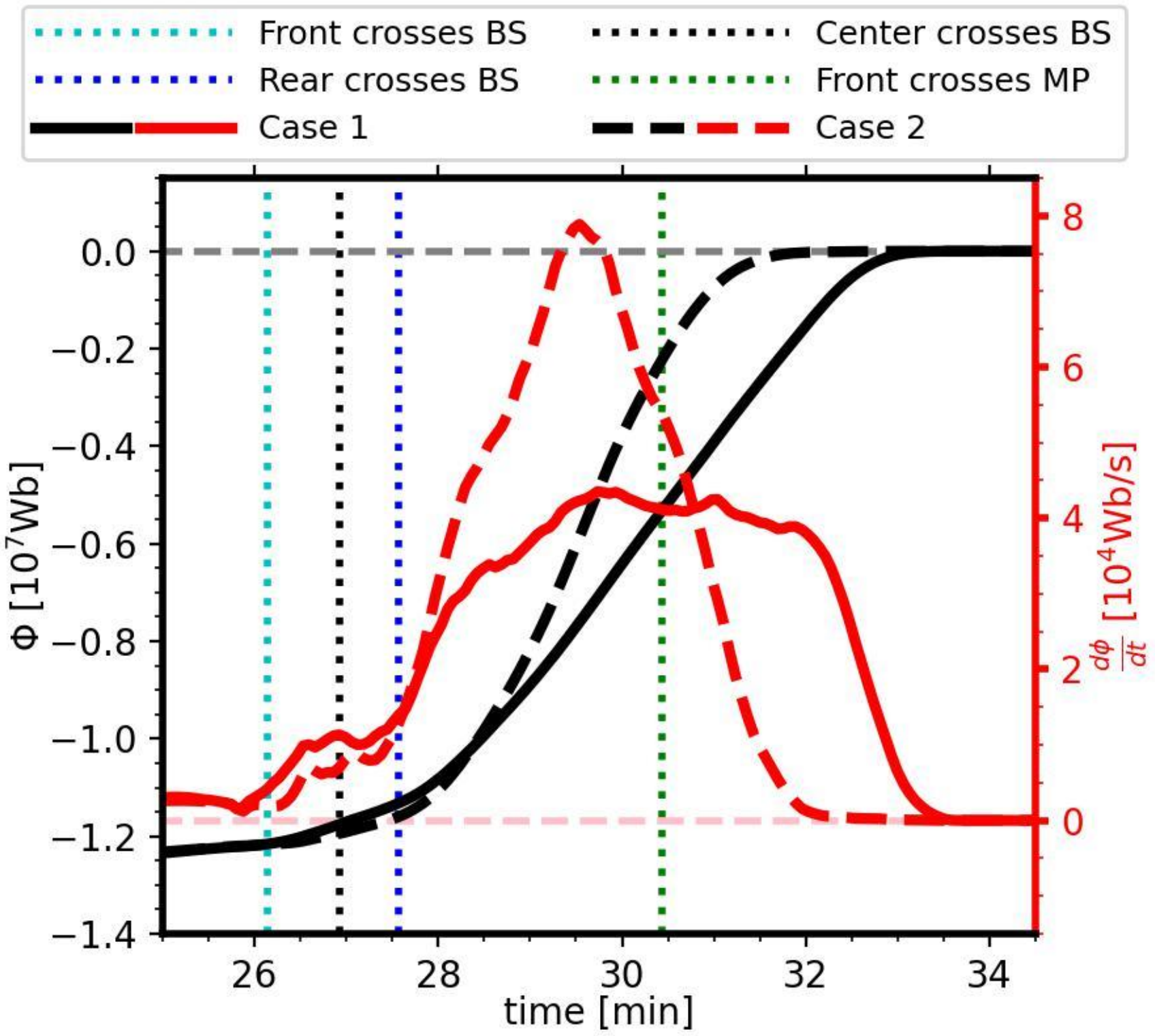

**Figure 1**. Time-evolution of the $B_z$ flux enclosed by the FT. Solid curves represent Case 1; dashed curves are Case 2. Black curves show the enclosed flux, labeled at the left axis; red curves show its time derivative, labeled on the right axis. Vertical dotted lines mark the time when the front (cyan), center (black), and rear (blue) of the Case-1 SFR reach the bow shock; the green dotted line marks the time when the Case-1 SFR reaches the magnetopause.

Figure 2a shows that, by $t = 28.2$ min, the Case-2 FT has crossed the bow shock but has not yet reached the magnetopause. As in Case 1 (Jia et al. 2026), $T_{//}$ cleanly delineates the FT boundary and is enhanced more strongly on the front surface than on the rear (Figs. 2b, d), whereas $T_\perp$ exhibits weaker boundary enhancement (Fig. 2c). Rather than resulting solely from uniform shock compression, the enhanced $T_{//}$ is attributed to magnetic reconnection at the FT surface, consistent with the reconnected 3D field lines (Fig. 2e). This reconnection also drives fast ion flows along the FT surface, with speeds exceeding the ambient magnetosheath flow (Fig. 2f).

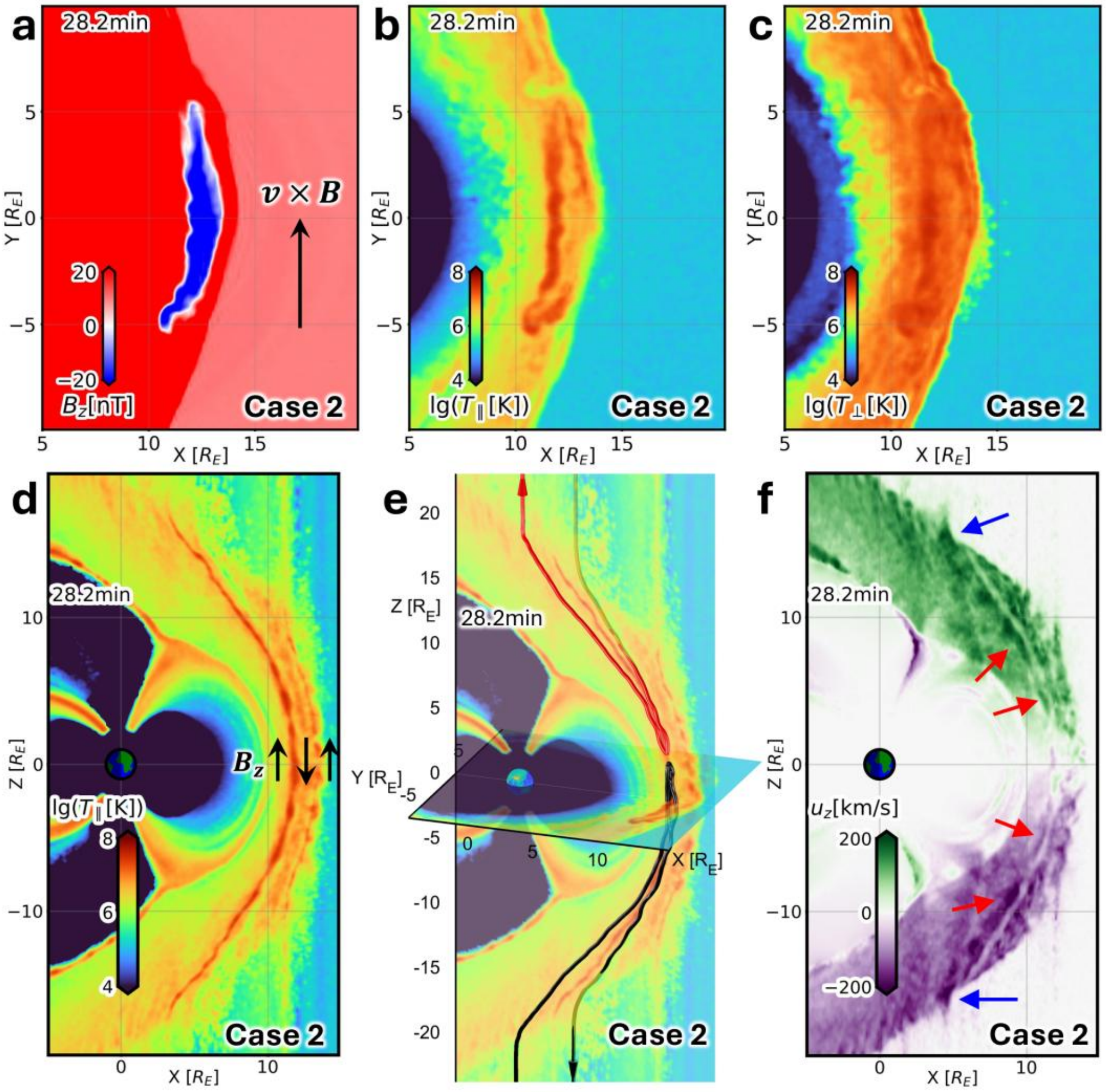

**Figure 2**. Case 2 at $t = 28.2$ min. Panels (a-c): $B_z$, $T_{//}$ and $T_{\perp}$ contours in the $z = 0$ plane, respectively. (d) $T_{//}$ in the meridional ($y = 0$) plane. (e) 3D view showing $T_{//}$ contours in the $z = 0$ and $y = 0$ planes, with two representative magnetic field lines illustrating reconnection on the FT’s front surface. (f) Ion bulk velocity $u_z$ component in the $y = 0$ plane. Black arrows in a) indicate the $-E$ direction, while in d) indicate the variation in $B_z$. In panel (f), red arrows highlight representative regions of surface flow, while blue arrows mark upstream structures on the bow shock.

As expected, the surface reconnection proceeds differently in the two cases. In Case 2, the interacting field meets across the FT surface with $\theta_{CA} \sim 180°$ shear (Figs. 2a, e), compared with the $\theta_{CA} \sim 90°$ in Case 1. Compression during bow-shock passage intensifies this strongly sheared, Harris-type current sheet, making it more susceptible to tearing-mode reconnection and fragmentation into multiple magnetic islands. Consequently, bead-like secondary structures develop earlier and are more prominent along the FT surface in Case 2, as indicated by localized $T_{//}$ enhancements (Fig. 2d), kinked field lines (Fig. 2e), and patchy $u_z$ flows (Fig. 2f). The resulting multiple reconnection sites accelerate the erosion of FT magnetic flux, consistent with the faster loss of $B_z$ flux in Case 2 (Fig. 1).

The 180° field reversal is concentrated across a surface TD, which is known to produce hot flow anomalies (HFAs) on bow-shock crossing, and solitary shocks in quasi-perpendicular upstream regions (Schwartz et al. 2000; Omidi & Sibeck 2007; Zhang et al. 2022; Kajdič et al. 2024). HFA-like flow patterns appear at $10 < |z| < 20\ R_E$ in both Case 1 (Jia et al. 2026, Fig. 3d) and Case 2 (Fig. 2f), consistent with both structures carrying strong surface current layers. Their surrounding magnetic topology, however, differs substantially.

In Case 1, the magnetic field undergoes an abrupt 90° shear across the SFR surface and then rotates gradually within the helical interior. The associated azimuthal, guide-field component and distributed internal rotation appear to stabilize the compressed surface current layer against rapid fragmentation, producing a more complex SFR-side transition with no clear solitary-shock signature. In contrast, Case 2 contains a field reversal confined to the TD, with the oppositely directed fields extending away from either side of the discontinuity. Bow-shock compression thins the TD and strengthens the surrounding magnetic field, favoring rapid reconnection and fragmentation (Fig. 3).

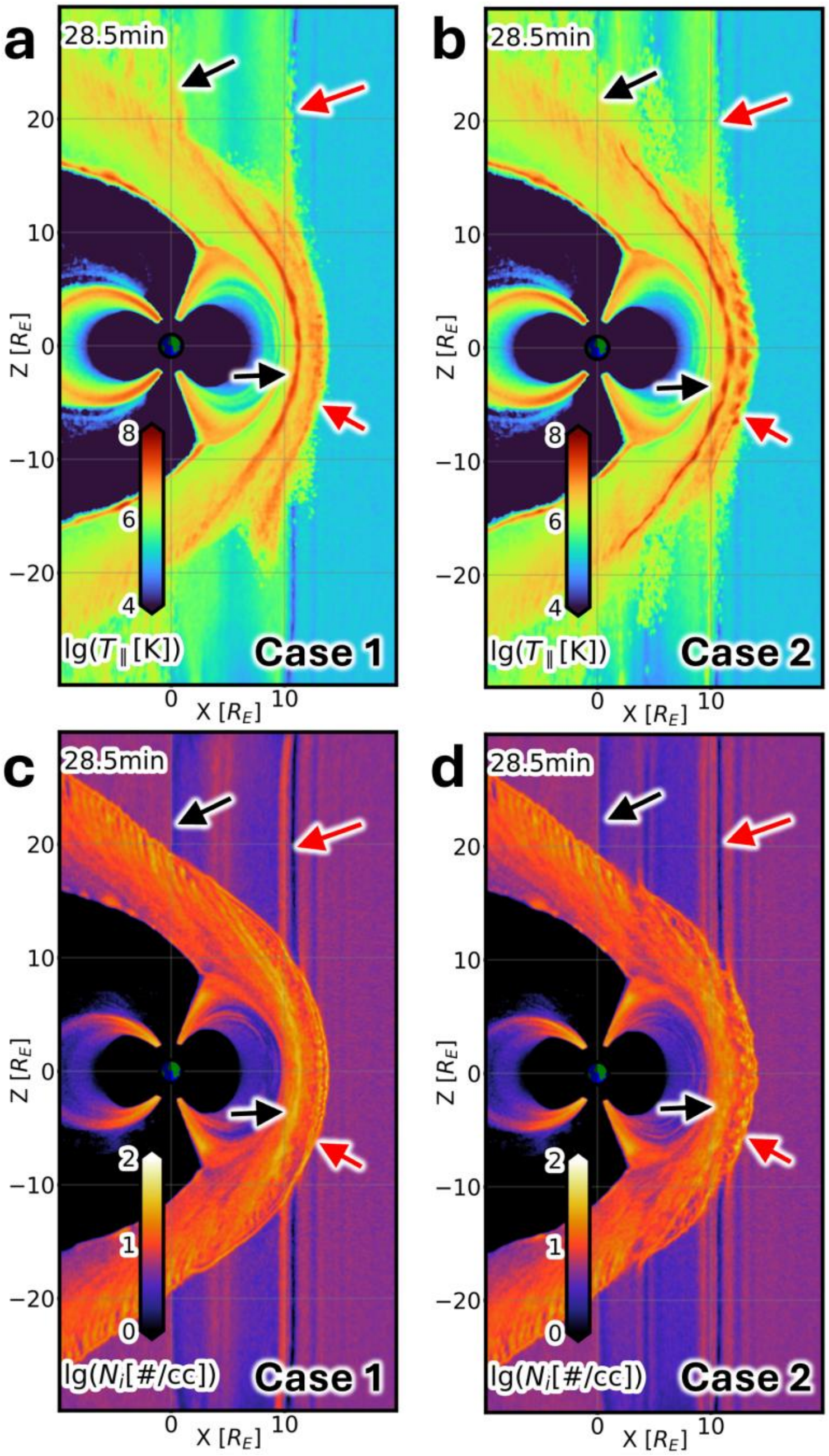

**Figure 3**. Comparison between Cases 1 & 2 at $t = 28.5$ min in the $y = 0$ plane. Panels (a, b) show $T_{//}$ contours, (c, d) show number density. Case 1 corresponds to (a, c) and Case 2 to (b, d). Black and red arrows highlight the front and rear surfaces of the SFR, respectively.

Fig. 3 further compares the two interactions 0.3 min later, when most of the FT is in the magnetosheath. Case 2 exhibits a $T_{//}$ enhancement in thicker layers than Case 1 (Figs. 3a and 3b), accompanied by greater density structuring and mixing across the TD (Figs. 3c and 3d). In Case 1, both $T_{//}$ and $n_i$ enhancements are concentrated near the front and rear SFR surfaces, particularly at the front, possibly reflecting fluctuations developed during solar-wind propagation as seen at $|z| > 20\ \mathrm{R_E}$.

Although similar upstream fluctuations occur in Case 2, its magnetosheath $n_\mathrm{i}$ enhancements are less confined to the FT surface and have lower peak values, while both $T_{//}$ and $n_\mathrm{i}$ exhibit larger-scale spatial variations. Nevertheless, Case 2 shows more pronounced $T_{//}$ enhancements along both the front and rear surfaces despite the lower number density, indicating greater parallel thermal energy per ion. The broader spatial variations may reflect weaker magnetic constraints on plasma redistribution in the absence of the coherent field component present in Case 1. Together with the larger magnetic shear, faster flux loss (Fig. 1), and surface structures described above, the enhanced parallel heating is consistent with a stronger contribution from reconnection in Case 2.

Downstream reconnection triggered by TD-bow-shock interactions and the formation of local kinetic-scale flux ropes have also been reported observationally (Bai et al. 2020; Hasegawa et al. 2023; Xiao et al. 2023). Associated fast shocks and density jumps can further complicate the interaction (Maynard et al. 2008; Y. Wang et al. 2024), consistent with reconnection-related fast-shock physics reviewed by Lin & Lee (1993). Magnetic reconnection may therefore be one of several contributors to the $T_{//}$ enhancement during bow-shock passage. Because these processes overlap spatially, their relative contributions cannot be determined reliably from the temperature contours alone. The next section therefore examines these mechanisms further.

## 3.2 Evolution of Parallel Heating and Standoff Distances

Fig. 4 compares the time evolution of the three configurations along the subsolar line. The $B_\mathrm{z}$ evolution follows the trend shown in Fig. 1, with Case 2 exhibiting a more rapid decrease than Cases 1 and 3. In general, because Case 3 behaves similarly to Case 1, further discussions focus primarily on Cases 1 and 2. The logarithmically spaced $T_{//}$ contours show that the front-surface heating layer remains thin in Case 1 but broadens in Case 2 from $t = 27$ to 31 min (Figs. 4d and 4e). At the rear surface, the enhancement is pronounced in Case 1 but weak in Case 2, reflecting the spatially nonuniform heating described in Section 3.1 and shown in Fig. 3b. These time histories extend the snapshot comparison by showing continued heating after the surfaces have crossed the bow shock. Together with the flux loss and reconnection-related structures described above, this evolution supports a substantial contribution from reconnection.

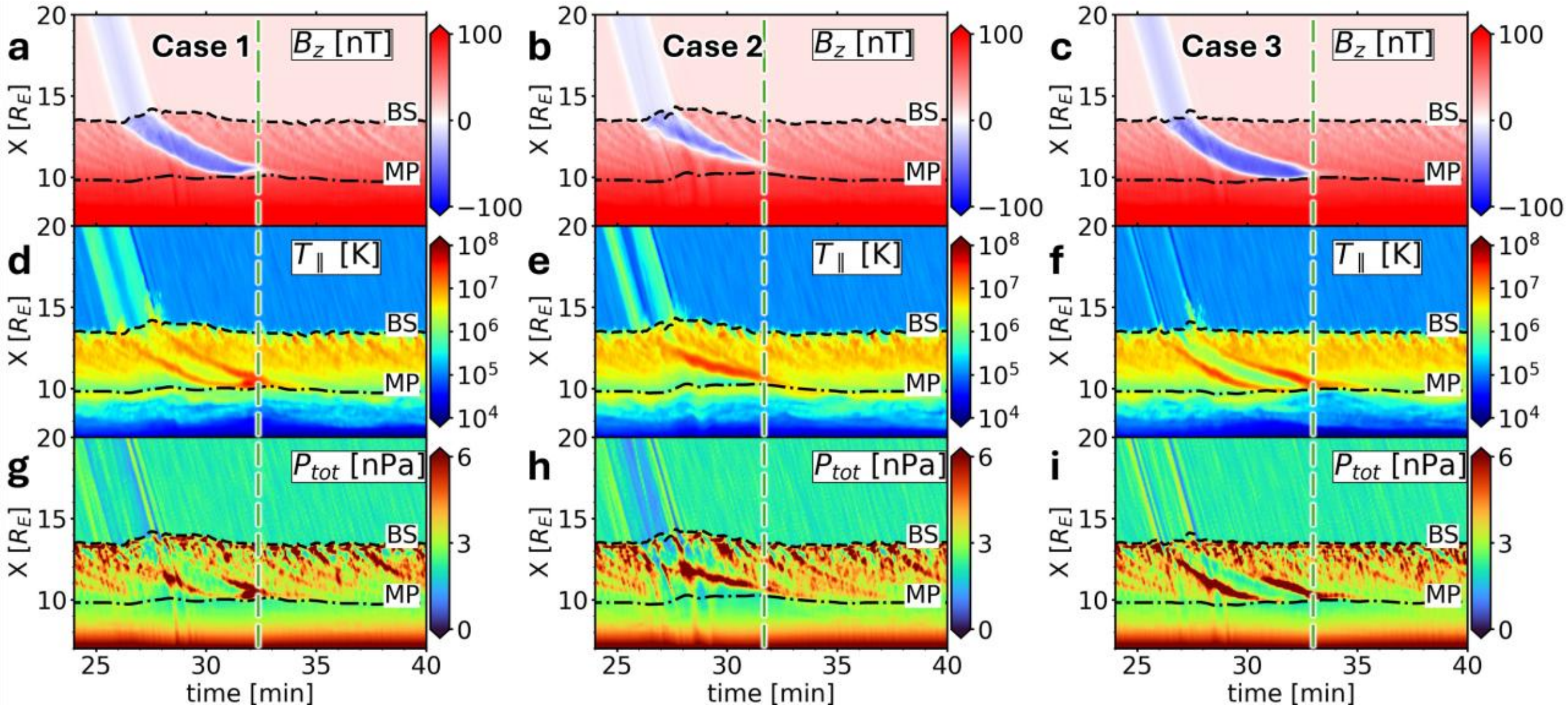

**Figure 4**. Time evolution of the bow-shock (dashed) and magnetopause (dash-dotted) standoff distances overplotted on time series of key parameters along the sun-Earth line. Panels (a-c) show $B_z$ contours that mark the FT boundary, (d-f) show $T_{//}$, and (g-i) show total pressure $p_{tot}$. Cases 1-3 are shown in the three columns as labeled, respectively. Vertical green dashed lines mark the approximate time when the negative-$B_z$ vanishes in this plane.

Fig. 4 also compares the bow-shock and magnetopause stand-off distances to assess how the three FT configurations affect the surrounding interaction region. Both distances are measured along the subsolar line: the bow shock is identified by the compression of $B_z$ (Fig. 1e of Li et al. 2025a), whereas the magnetopause is identified by the open-closed boundary of magnetic field lines in the topology maps (not shown). To interpret these boundary responses, we use the upstream pressure at $t = 25.3$ min as a reference for the subsequent comparison. At this time, the entire FT has entered the simulation domain, and its leading edge is at $x = 17$ $R_E$, slightly upstream of the bow shock. We calculate the average and maximum total pressure, $p_{tot} = p_{dy} + p_{th} + p_B$, along the Sun-Earth line within $r' \leq 1.1$, a sampling region that includes perturbations near the FT surface. Both values are normalized by the background $p_{tot}$ ($t = 25.3$ min) = 2.2 nPa and listed in Table 1. The weak upstream pressure variability from $t = 25$ to 27 min (Figs. 4g-i) suggests that the estimates are relatively insensitive to the precise sampling time. Because $\frac{p_{dy}}{p_{tot}} \approx 1$ and its background value is $p_{dy} = 2.1$ nPa, normalizing the corresponding dynamic-pressure estimates by $p_{dy}$ yields similar results.

**Table 1.** Average and maximum normalized total pressure, $p'_{tot} = \frac{p_{tot}}{2.2nP_a}$, of the incoming structures, and maximum standoff distances of the bow shock (BS) and magnetopause (MP) in the initial state and during the evolution of the simulation cases.

| Quantity | Initial state | Case 1 | Case 2 | Case 3 | Case 4 |
| --- | --- | --- | --- | --- | --- |
| Normalized total pressure | | | | | |
| Average | 1 | 0.9 | 0.8 | 1 | 0.9 |
| Maximum | 1 | 1.8 | 1.2 | 1.5 | 2 |
| Subsolar distance ($R_E$) | | | | | |
| BS | 13.5 | 14.2 | 14.3 | 14.1 | 14.0 |
| ΔBS | 0 | 0.7 | 0.8 | 0.6 | 0.5 |
| MP | 9.8 | 10.1 | 10.3 | 10.0 | 10.3 |
| ΔMP | 0 | 0.3 | 0.5 | 0.2 | 0.5 |

During their convection with the solar wind, the initialized FTs in Cases 1 and 2 show a decrease in their internal density, consistent with expansion, and thus a reduction in both $p_{dy}$ and averaged $p_{tot}$. In contrast, the normalized average $p'_{tot}$ in Case 3 remains close to 1, consistent with its reduced expansion. At the same time, all cases exhibit substantial local pressure variations, reflected by the larger maximum values in Table 1 and by the pressure perturbations near the surfaces of the incoming structures in Fig. 4g-i. The corresponding peak bow-shock and magnetopause standoff distances are also summarized in Table 1. Case 4 is included for completeness but is not discussed further here because its boundary displacements fall within the same range as those of Cases 1-3.

As each FT traverses the dayside magnetosheath, both the bow shock and magnetopause expand sunward in Cases 1 & 2 (Figs. 4 g, h) and then relax toward their pre-event positions after the FTs fragment and leave the equatorial plane. In contrast, Case 3 produces only modest perturbations in the subsolar, quasi-perpendicular bow-shock sector (see reviews by Eastwood et al. 2005; Zhang et al. 2022), apart from brief disturbances associated with the leading and trailing surfaces (Fig. 4f). These differences are broadly consistent with pressure balance across the bow shock: Cases 1 and 2 have lower average $p_{tot}$ and larger bow-shock stand-off distances, whereas Case 3 maintains an average $p_{tot}$ close to the background value and produces a smaller displacement. This suggests that SFRs with only small variations in $p_{tot}$, consistent with the statistical properties of solar-wind SFRs (Hu et al. 2018), are not expected to substantially alter the bow-shock stand-off distance.

In the magnetosheath, Cases 1 & 2 evolve differently. The Case 1 SFR persists longer than the Case 2 FT (Figs. 4 a, b), consistent with its slower loss of $B_z$ flux (Fig 1). Likewise, the region of enhanced $T_{//}$ at the leading edge is thicker in Case 2 (Fig. 4e) than in Case 1 (Fig. 4d), consistent with stronger reconnection-driven mixing in Case 2. Despite these differences, the associated reconnection and mixing produce little additional change in the magnetopause stand-off distance (Table 1), suggesting that magnetopause motion is not the primary driver of the polar-region responses (C. P. Wang et al. 2025). The localized high-pressure bands associated with the enhanced-$T_{//}$ layers are oriented predominantly tangential to the magnetopause (Figs. 4g-i) and therefore contribute little to the normal pressure balance. Case 3 (Fig 4 c) evolves similarly to Case 1 but persists approximately 0.5 min longer at the subsolar magnetopause. This longer persistence is consistent with the suppressed surface expansion in Case 3, which may also reduce surface erosion.

### 3.3 Interactions after Breakup

After the FTs bifurcate in Stage III, their remnants retreat in different shapes in the $y = 0$ plane (Figs. 5-6). At $t = 33.5$ min, the tips of the two segments have receded to $|z| \approx 6$ $R_E$ in Case 1 and $|z| \approx 10$ $R_E$ in Cases 2 & 4 (Figs. 5a-c). Case 3 (not shown) retains a morphology similar to Case 1 in the $y = 0$ plane, but its segments retreat more slowly: it persists approximately 1 min longer in the $z = 0$ plane than Case 1, consistent with its slower erosion. Among cases 1-3, the different survival times are therefore consistent with their different rates of $B_z$-flux loss (Fig. 1). More broadly, the contrast with Case 4 shows that representing an SFR by a single-point, planar upstream driver can alter its downstream persistence and evolution relative to a fully 3D structure. Case 3 is not included in the subsequent detailed comparisons because its evolution remains qualitatively similar to Case 1.

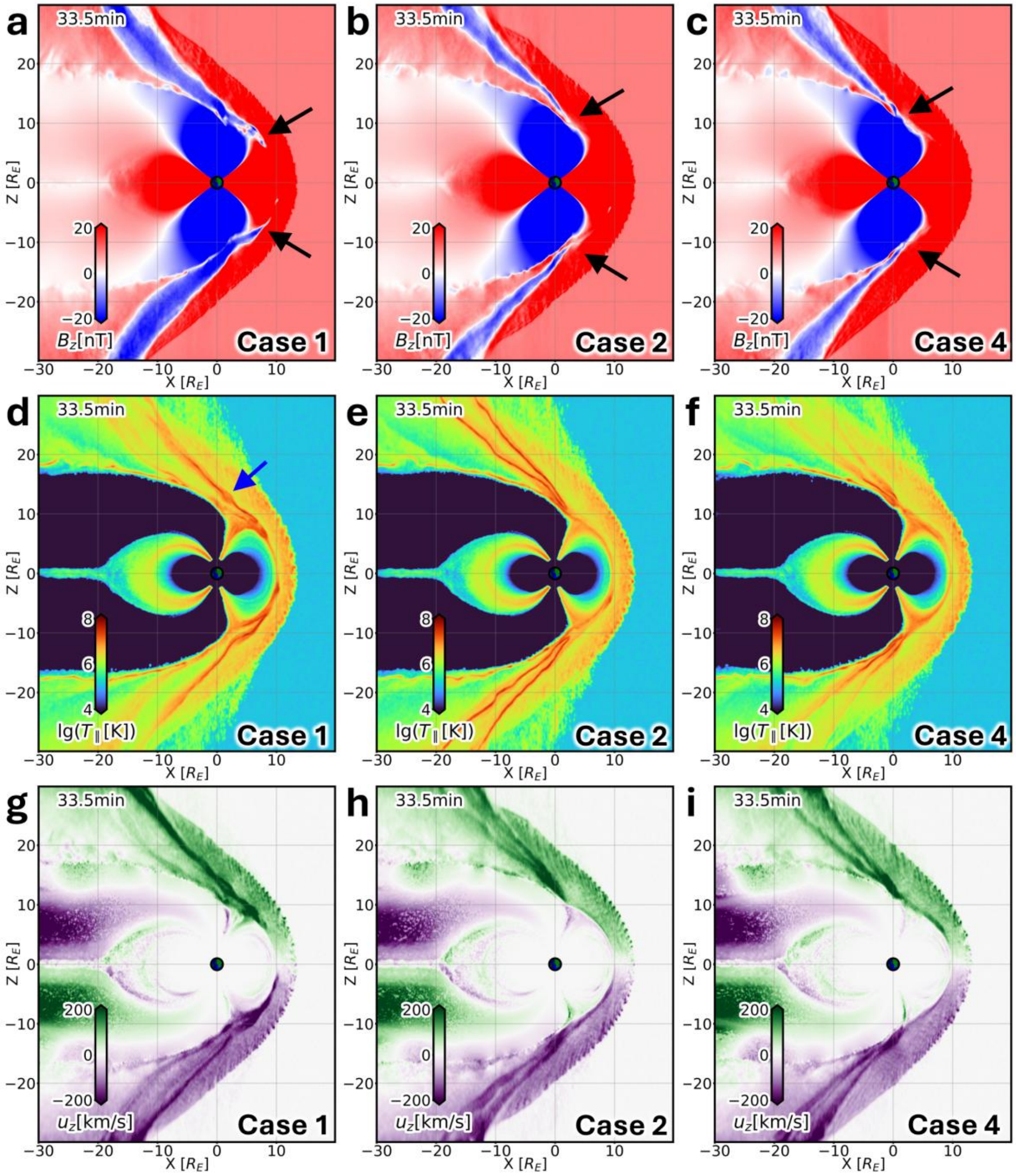

**Figure 5**. Case 1, Case 2, and Case 4 at $t = 33.5$ min in the $y = 0$ plane. Panels (a-c) show $B_z$ contours with black arrows highlighting the retreating ends of the SFR segments, (d-f) show $T_{//}$ with a blue arrow pointing to a knot-like structure, and (g-i) show ion bulk velocity component $u_z$. Panels (a, d, g) correspond to Case 1, (b, e, h) to Case 2, and (c, f, i) to Case 4, as labeled.

As shown by Jia et al. (2026), $T_{//}$ delineates the SFR boundary and surface-layer structures. At $t = 33.5$ min, Case 1 exhibits a more structured surface, with knot-like features (likely FTEs) appearing north-south asymmetrically between $5 < z < 15$ $R_E$ and $-5 < z < 0$ $R_E$.

This asymmetry is consistent with the earlier Stage I asymmetry at $t = 28.5$ (Jia et al. 2026, Fig. 3). By contrast, Case 2 displays a thinner and more intense $T_{//}$ layer across the remaining FT surface (Figs. 5 d-e). The lack of thick boundary layers or knot-like structures at $|z| > 10\ R_E$ suggests weaker local reconnection here.

Because the surface magnetic field is tangential to the FT surface, the elevated $T_{//}$ in Case 2 likely reflects two effects: (1) Ions may have been accelerated earlier by reconnection at lower latitudes. Earlier at $t = 28.5$ min, $T_{//} \sim 10^8$ K already appears on the front surface for $10 < |z| < 20\ R_E$ (Fig. 3b). Ions with $T_{//} \sim 10^8$ K have thermal speeds $> 10^3$ km $s^{-1}$, allowing them to travel ~10 $R_E$ per minute and reach $|z| > 30\ R_E$ in several minutes. (2) Surface ions can be previously heated during bow shock interaction. At $t = 28.2$ min, $T_{//}$ is already $\sim 10^8$ K on the front surface for $|z| > 10\ R_E$ (Figs. 2d, 3b), and is further amplified after bow-shock crossing. In Case 1, $T_{//}$ at $|z| > 20\ R_E$ is lower (Fig. 5d) despite $|u_z|$ ~200 km $s^{-1}$, because the helical surface field bends ion motion around the SFR and limits direct transport along $z$.

The resulting $u_z$ patterns differ accordingly between Cases 1, 2 & 4. Case 1 shows structured rear-surface flows on the SFR (Fig. 5g), consistent with the $T_{//}$ knots (Fig. 5d) and indicating stronger rear-surface reconnection. Case 2 also shows $u_z$ inside the FT exceeding the ambient magnetosheath flow, but with less spatial structures (Figs. 5e, h), consistent with weaker reconnection at this stage. These differences extend into the cusp regions: Case 1 produces high-latitude inflows and low-latitude outflows, consistent with newly opened terrestrial field lines produced by low-latitude reconnection moving toward the higher latitudes (Fig. 5g). In contrast, Case 2 shows mostly inflow, consistent with high-latitude reconnection with the background IMF (Fig 5h). The downward flows in the nightside cusps in Cases 1, 2 & 4 match the expected signature of high-latitude reconnection under northward IMF, where magnetic tension drives reconnected field lines sunward. In the absence of a coherent helical component, the Case 4 SFR segments (Figs. 5c, f, i) evolve more similarly to Case 2 than to Case 1.

By $t = 34.5$ min, both FT segments continue convecting tailward, but more slowly in Case 1 (Fig. 6a) than in Case 2 (Fig. 6b), consistent with Fig. 5 and with the larger residual $B_z$ flux in the SFR. By this time, the $T_{//}$ profiles in Cases 1-2 no longer show clear reconnection knots, consistent with reduced compression (Jia et al. 2026) and weaker reconnection on the flanks of the magnetosphere.

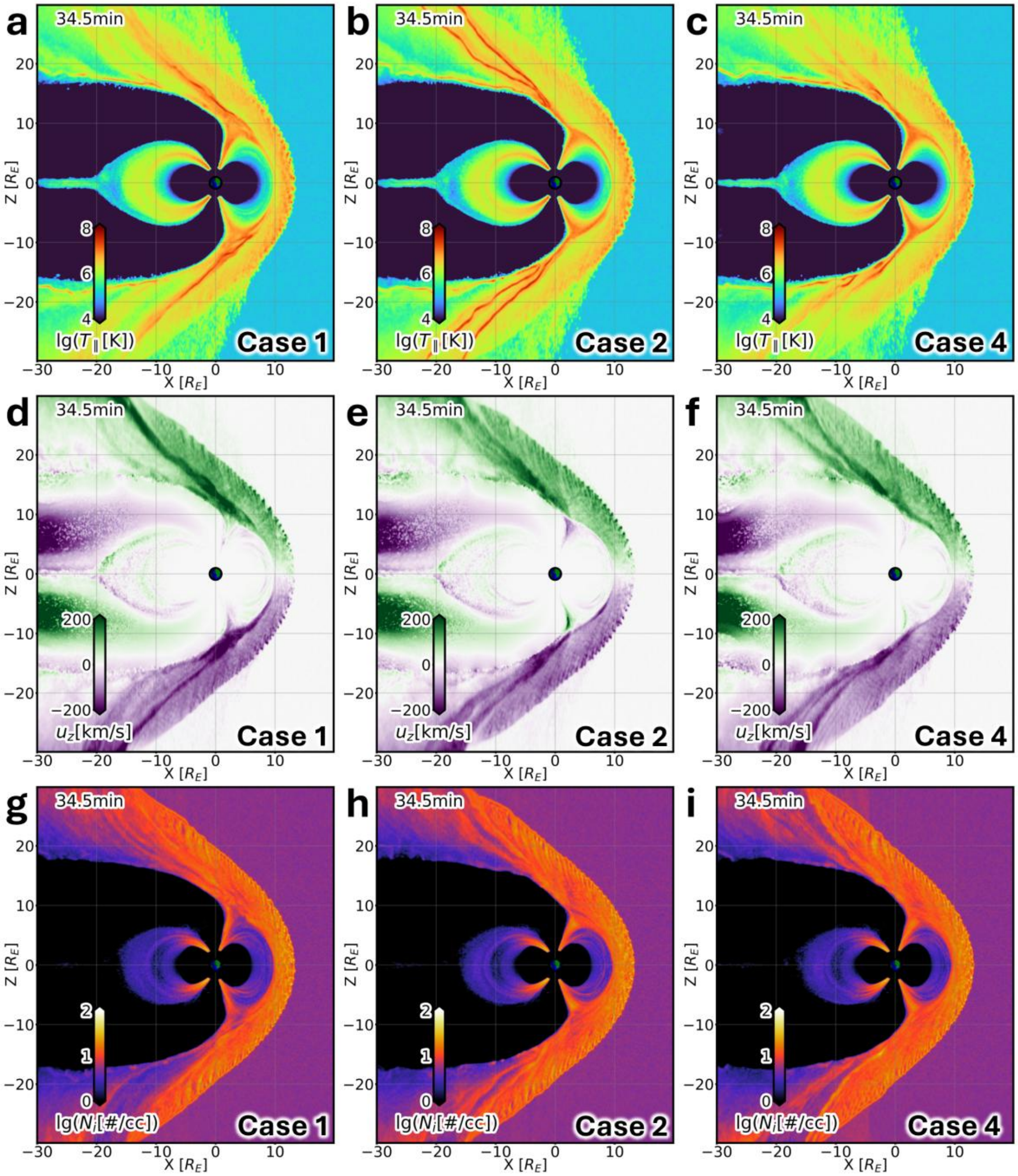

**Figure 6**. Comparison between Cases 1, 2 & 4 at $t$ = 34.5 min. Panels (a-f) follow the same convention as Fig. 5(d-i), while panels (g-i) show density of the three cases, as labeled.

Despite the overall reduction of reconnection after breakup and the tailward motion of the FT segments, the $u_z$ patterns in the cusps continue to differ between Case 1 and Case 2. In Case 1, the earlier outflow regions move toward the tailward side of the cusp, suggesting that plasma is carried downstream with the retreating segments (Fig. 6d). In contrast, Case 2 retains downward flows towards the ionospheric boundary (Fig. 6e). Correspondingly, the plasma density responds oppositely, with depletion in Case 1 at the sunward side of the cusps (Fig. 6g) and compression in Case 2 (Fig. 6h). In contrast, Case 4, which imposes an initially spatially uniform $B_y$, produces a quantitatively different system response, demonstrating that single-point upstream values may not fully represent the magnetospheric impact of a 3D mesoscale structure.

In summary, Stage III reconnection is weaker than Stage II reconnection because compression is reduced on the flanks of the magnetosheath. Nevertheless, the weaker reconnection still drives distinct cusp-flow responses, including opposite flow directions when comparing Case 1 with the non-helical or single-point-driven cases. We therefore examine the cusp region in more detail to quantify these differences.

### 3.4 The 3D Configuration of a “Broken” Flux Rope

Because magnetic field is solenoidal ($\nabla \cdot \mathbf{B} = 0$), magnetic field lines cannot terminate. Thus, once the rope-like structure is “broken” in Stage III, it should not be interpreted as a mechanically severed rope. Instead, field lines in each remnant segment must remain reconnected to, or reconnect with, the surrounding magnetic field. Representative field lines at $t = 34.5$ min clarify this 3D topology (Fig. 7a).

In Case 1, surface reconnection during Stages I-II in the magnetosheath links the northward IMF to the SFR’s azimuthal $B_\varphi$ component (see Jia et al. 2026, Fig. 8). The reconnected flux then advects tailward during Stage III (red line in Fig. 7a). As front-rear asymmetric erosion proceeds, the poleward retreat of reconnected $B_\varphi$ also slips around the SFR surface and distorts the attached segment of northward IMF (blue line in Fig. 7a), likely through torsional Alfvénic perturbations (Edwin and Roberts 1983; Van Doorsselaere et al. 2008; Jia et al. 2024a). This slippage enhances the azimuthal component of the IMF-connected segment while depleting it on the residual SFR surface. Because $B_z$ reverses sign across the reconnected sections, the apparent helicity also reverses: the IMF-connected segment acquires left-handed helicity, whereas the remaining SFR surface field retains right-handed helicity. The radius-dependent helicity resembles a reversed-field pinch (RFP) state, a lower-free-energy magnetic topology known in laboratory plasmas (Schwarzschild 1981; Ji et al. 1994; Fiksel et al. 2009; Marrelli et al. 2021).

Near the subsolar region during Stage II, reconnection in Case 1 links the northward terrestrial field to both the SFR’s azimuthal and axial components. Magnetic tension then pulls the reconnected core field toward the cusp (Figs. 5 a, d; also see Jia et al. 2026, Figs. 7-8), consistent with the Dungey cycle convection (Dungey, 1961; and reviewed by Southwood 2021). During Stage III, the reconnected SFR flux convects from the dayside cusp toward the tail (green lines in Fig. 7a), pulling cusp plasma outward and tailward. This motion produces a density depletion on the low-latitude side of the cusp and pileup on the high-latitude side, consistent with the cusp outflow patterns (Figs. 6 d, g).

By $t = 38$ min, the region of negative $B_z$ extends to $x < 0$, $|z| > 15$ $R_E$ (Fig. 7b), while enhanced $T_{//}$ remains concentrated along SFR field lines and extends to the magnetopause (Fig.

7c). By this time, most of the SFR’s magnetic flux has reconnected with the surrounding IMF, allowing the remnant structures to convect downstream. On the dayside, the overlapping closed field lines are consistent with reconnection involving the SFR’s azimuthal field and indicate out-of-plane transport, further complicating the cusp flow. As the SFR remnants subsequently convect down the magnetotail, they leave behind a closed magnetosphere immersed in the northward IMF. By $t = 52.5$ min, after the SFR has completely passed through this region, the magnetosphere returns to a state resembling its initial configuration, and the reclosed terrestrial field lines are free to convect back toward the dayside, completing the Dungey cycle pathway (Fig. 7d).

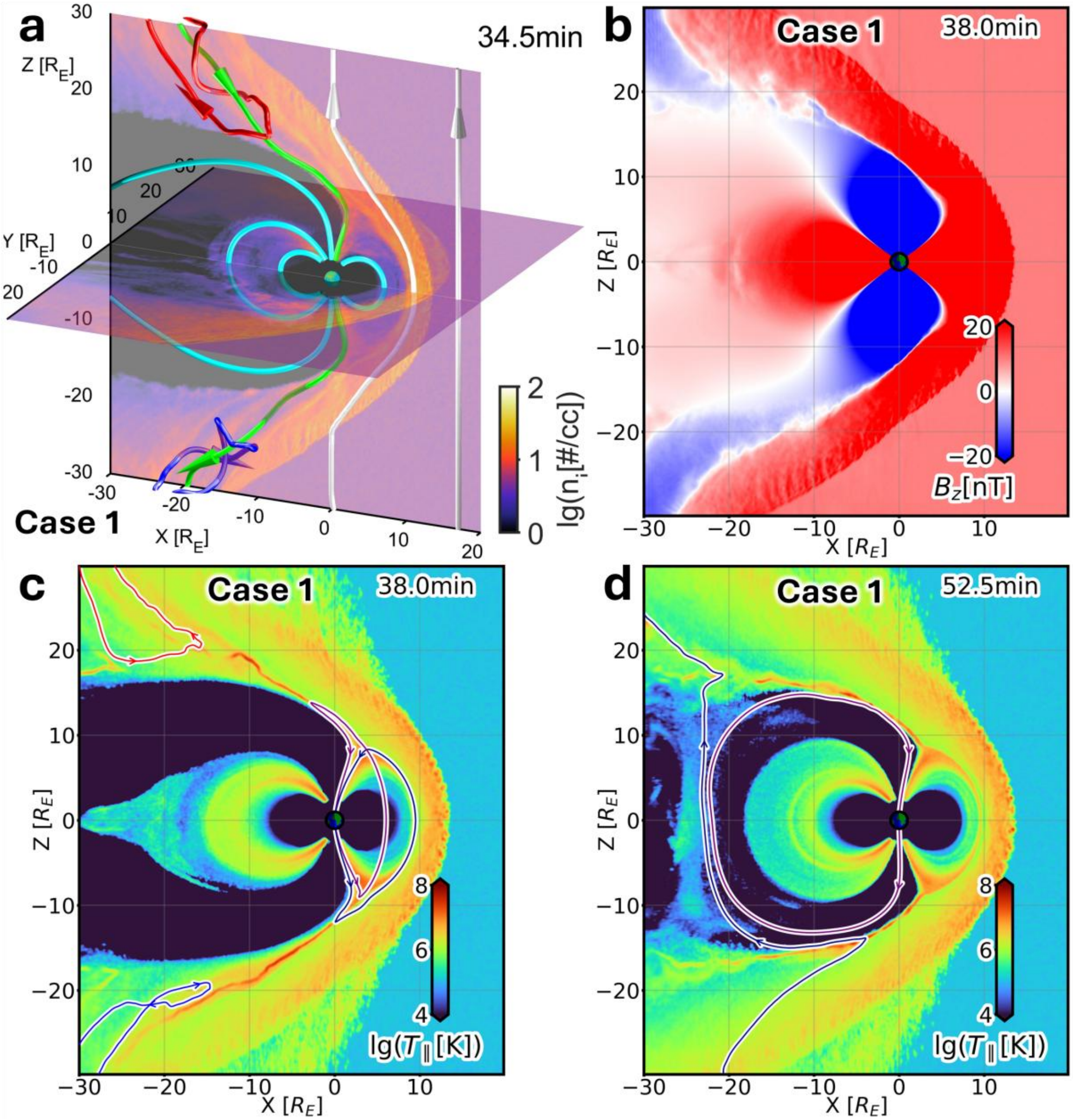

**Figure 7**. Remnants of the “broken” SFR in Case 1. (a) 3D number density contours on two planes, with representative magnetic field lines at $t = 34.5$ min. (b-c) Contours of $B_z$ and $T_{//}$ in the $y = 0$ plane at $t = 38$ min. (d) $T_{//}$ at $t = 52.5$ min, illustrating a quasi-steady state after the interaction. Representative 3D magnetic field lines are traced and projected onto the $y = 0$ plane in panels (c) & (d), colored differently to distinguish individual lines.

### 3.5 Precipitation at the Polar Cap Boundary

Because the inner magnetosphere and ionosphere are treated approximately in this model, we do not attempt a full system-level assessment. Instead, we use polar precipitation as a proxy for SFR’s effect on the magnetosphere (Li et al 2025b; C. P. Wang et al., 2024). As shown in the companion paper (Jia et al. 2026), by $t = 31.5$ min, near the beginning of Stage II in Case 1, magnetic reconnection has already generated well-developed surface flux ropes (Fig. 8a). By contrast, the Case-2 topology is simpler, with no FTE-like structures on the FT surface (types 4/5 in Fig. 8b). This simpler topology is consistent with the weaker surface structuring seen later in the $T_{//}$ patterns at $t = 33.5$ and 34.5 min. Their polar-cap connectivities also differ. Nevertheless, the early-time polar-cap perturbations are comparable across the cases (Figs. 8 c-f), including Case 4 (not shown), indicating that much of the reconnection-driven precipitation has not yet reached the ionospheric boundary.

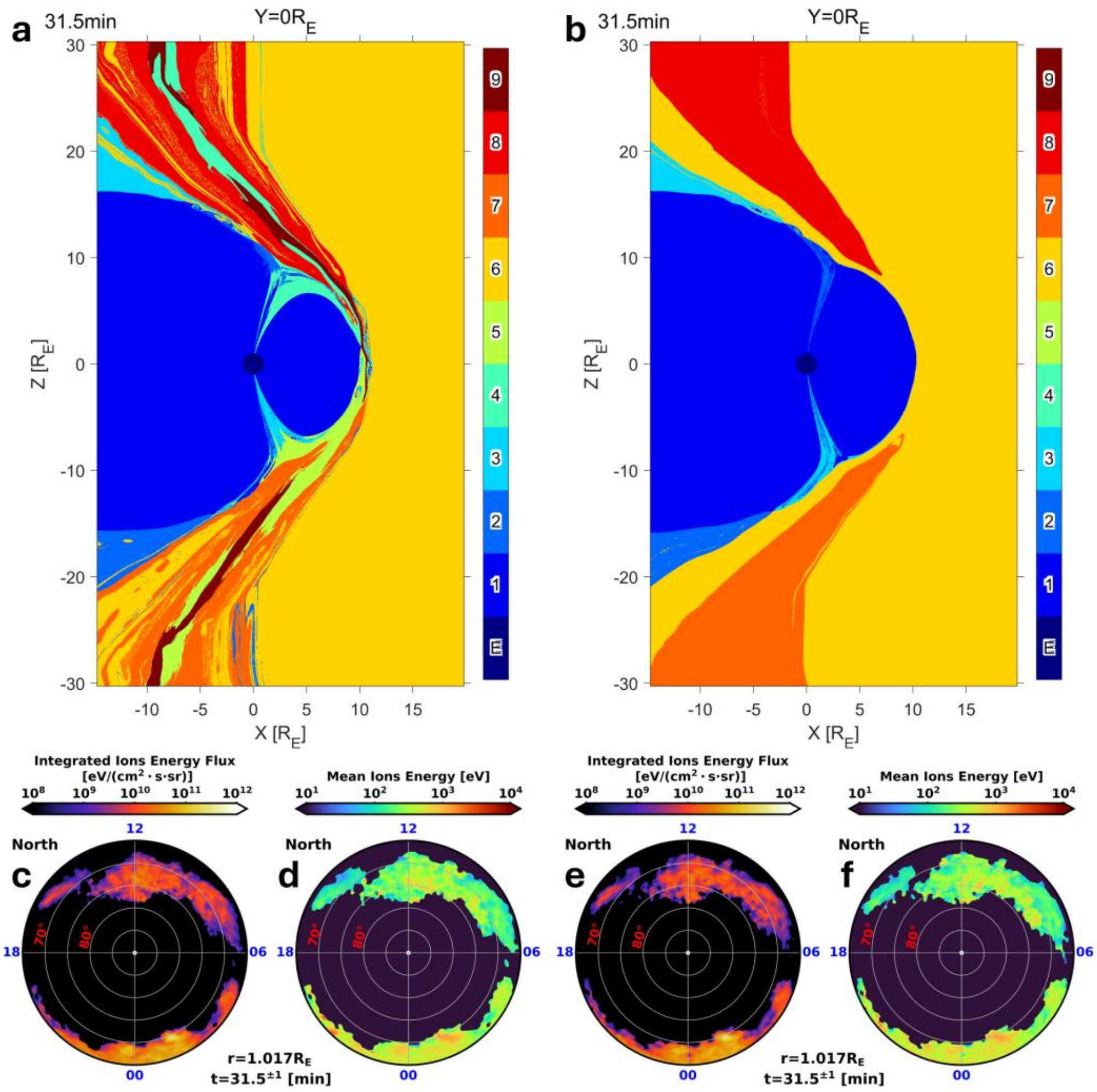

**Figure 8**. Magnetic topology at $t = 31.5$ min in the $y = 0$ plane for Case 1 (a) and Case 2 (b). Each pixel is color-coded by the magnetic field connectivity of the intersecting field lines: E, Earth body; 1, closed north-south terrestrial field; 2, open field from north pole to the IMF; 3, open field connecting south pole to the IMF; 4, open field connecting north pole with FT’s northern segment; 5, open field connecting south pole with FT’s southern segment; 6, IMF-IMF; 7, FT southern segment to IMF; 8, FT northern segment to IMF; 9, FT north-south connection. Panels (c-f) show modeled particle precipitation at the northern polar cap: (c-d) for Case 1, (e-f) for Case 2. (c, e) show total energy flux; (d, f) show average ion energy.

By $t = 33.5$ and 34.5 min during Stage III, the polar-cap precipitation patterns begin to diverge among Cases 1, 2 & 4 (Fig. 9). Relative to $t = 31.5$ min (Figs. 8 c-f), the nightside precipitation remains comparable among all cases (not shown), whereas dayside precipitation intensifies substantially in Case 1 between 75° and 80° latitude and over a smaller region in Case 4. The cusp precipitation, with mean ion energy of order ~1keV, is spatially and temporally consistent with the cusp inflow pattern caused by earlier low-latitude reconnection. For example, the dayside outflow at $t = 33.5$ min and its tailward displacement by $t = 34.5$ min are consistent with the dayside cusp precipitation intensification over the same interval. Similar patterns are also present in the southern polar cap (not shown). The Case-4 precipitation peak, although weaker than Case 1, is also associated with low-latitude reconnection involving the southward $B_z$ component.

The stronger Case-1 precipitation may reflect several combined effects: (1) low-latitude reconnection; (2) SFR-driven enhancement of the tailward convection of the reconnected field (green line in Fig. 7a); and (3) energetic particles that appeared along the SFR’s core field after bow-shock crossing (Jia et al. 2026, Fig. 10). More focused analysis will be needed to separate these contributions and quantify the precipitation enhancement driven specifically by SFRs.

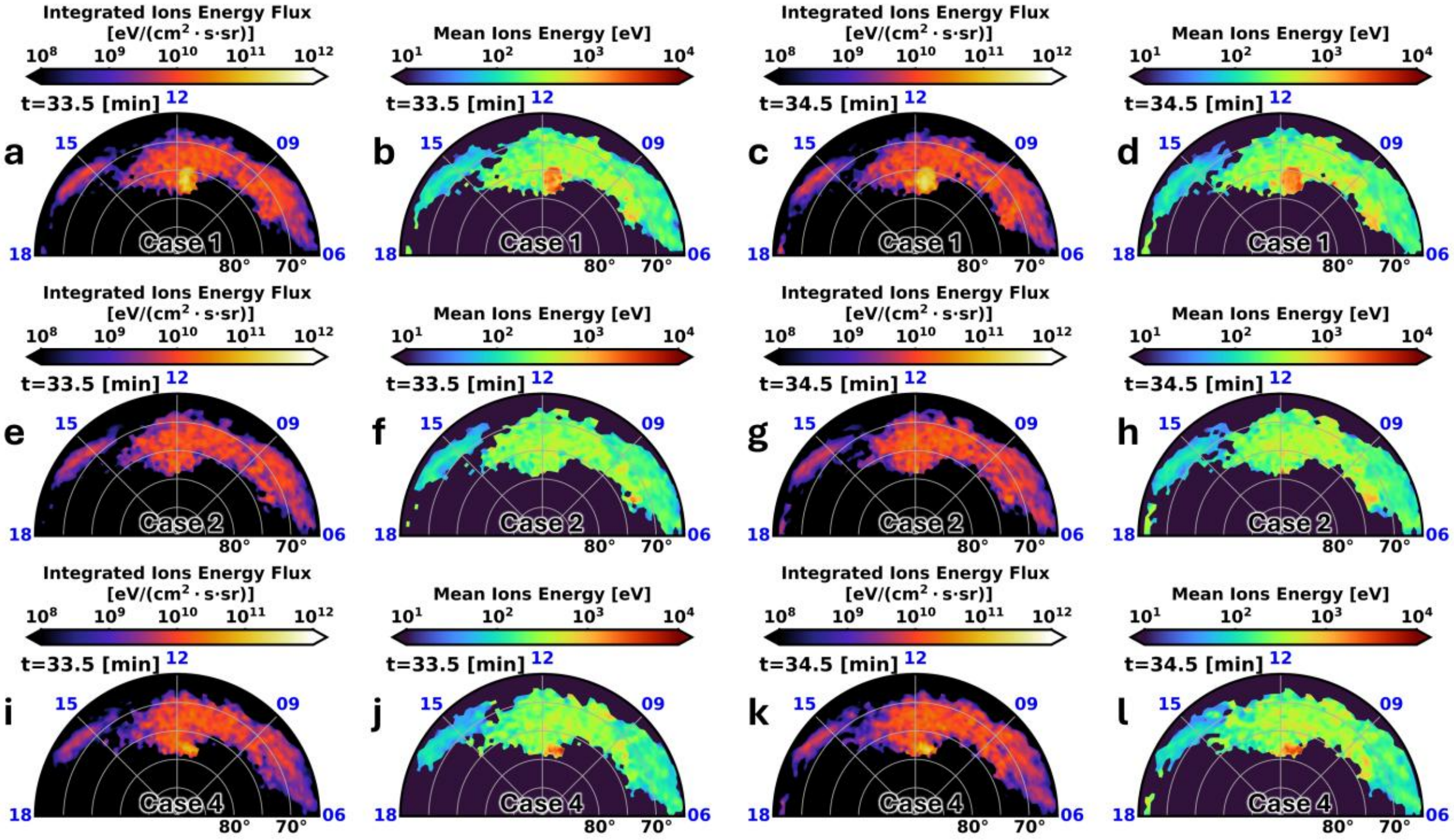

**Figure 9**. Dayside northern polar-cap particle precipitation, following the same convention as Fig. 8. Panels (a-d) are Case 1, (e-h) Case 2, and (i-l) Case 4. Color contours show energy flux (a, c, e, g, i, k) and average ion energy (b, d, f, h, j, l). The left two columns show $t$ = 33.5 min, and the right two columns show $t$ = 34.5 min.

## 4 Discussion and Conclusions

Although SFRs exhibit pronounced reconnection and surface dynamics, our simulations indicate that, in the absence of substantial $p_{dy}$ variations, they do not significantly alter the global bow-shock or magnetopause standoff distances. The comparison between Cases 1 and 3 suggests that the boundary motion in Cases 1 and 2 is mainly associated with free expansion of the initialized flux tubes, rather than with SFR helicity itself. Even with a force-balanced configuration, some expansion and relaxation can arise during free convection because the discontinuous jumps in **B** and **j** at the SFR surface are represented on a finite-resolution grid (Jia et al. 2024a). The resulting perturbations are already evident before the SFR reaches the bow shock in Fig. 4. The reduced-pressure setup used in Case 3 therefore provides a practical approach for suppressing this expansion and assessing its influence on the subsequent magnetospheric response. However, minimizing evolution is not necessarily equivalent to reproducing the physical propagation of a solar-wind flux rope. At least for the large-scale flux ropes associated with ICMEs at 1 AU, multipoint observations reveal appreciable transverse variability across their cross sections (Lugaz et al. 2018; Ala-Lahti et al. 2020). Future observational and simulation studies are therefore needed to distinguish initialization-related relaxation from physical SFR evolution and to determine which upstream configurations most realistically represent SFRs arriving at Earth, as well as, more generally, how magnetic structures with sharp boundaries evolve during propagation through the solar wind (e.g., Ma et al. 2025).

With a spatial resolution coarser than the ion inertial length, the global hybrid simulations presented here do not resolve ion- and sub-ion-scale reconnection physics or the formation and initial growth of secondary flux ropes, which require global PIC simulation studies with higher-resolution grid concentrated at the SFR surface. The present comparison therefore focuses on the global-scale products of reconnection, particularly magnetic-flux erosion and the temporal evolution of field-line topology.

Together with the companion paper, which examined SFR surface reconnection and ion acceleration, the present study shows that the principal consequences of an ~ 10 $R_E$-scale SFR include axial-flux erosion in the magnetosheath, the formation of secondary flux ropes near the magnetopause, and the accumulation of high-energy ions in the SFR. For SFRs with a southward axial field, additional consequences include efficient low-latitude magnetopause reconnection, distinct cusp-flow patterns, and localized polar-cap precipitation. The corresponding responses to SFRs with other orientations remain to be investigated in future studies.

After breakup, the “broken” SFR exhibits two types of magnetic connectivity. Core flux that reconnects with terrestrial field lines joins the Dungey cycle, driving bulk outflow and enabling energetic ion access to the cusps. Surface flux reconnects with the IMF, redistributes around the front and rear surfaces, forms a partial RFP-like configuration, and convects downstream. With reconnection-driven flow signatures, Case 1’s input to the ionosphere is fundamentally different from those in Cases 2 and 4: the finite size and helical topology of the SFR localize precipitation into confined spots and intensifies the precipitation.

The simulated cusp response is consistent with recent observational constraints on cusp ion energization. Tian et al. (2024; 2025) showed that significant ion energy outflows are frequently observed in the mid-altitude cusp and that Earthward Poynting flux is the most likely energy source for ion energization. In our Case 1 simulation, localized precipitation is colocated with strong cusp outflows, suggesting that SFR-driven reconnection may provide an upstream source of Alfvénic or quasi-static energy flux that can be converted into cusp ion energization. The helicity redistribution after reconnection may also generate torsional Alfvénic perturbations along newly opened field lines. Targeted event studies combining multipoint observations and global kinetic modeling will be needed to test whether SFR-driven Alfvénic energy deposition can produce the localized auroral and cusp outflow signatures predicted here.

These conclusions apply to cases with a strong axial $B_z$ component. For a SFR of size comparable to $R_0$, a $y$ offset in its impact location would introduce additional dawn-dusk asymmetry into the interaction and the associated cusp response. Nevertheless, the general reconnection and precipitation processes identified here may still occur. Horizontally oriented SFRs (e.g. X.-Y. Zhang et al. 2013; Park et al. 2018) may also affect the cusp differently and require separate investigations. Some SFRs may also carry $p_{dy}$ variations that should be constrained by observations and incorporated into future investigations. Moreover, the evolution of structured solar-wind drivers between L1 and Earth should be considered when comparing simulations with observations (Lai et al. 2024; Allen et al. 2025; Lugaz et al. 2025). The effects of these parameters remain to be explored in future studies.

The comparison between the fully 3D SFR inflow in Case 1 and the 1D single-point inflow in Case 4 reveals significant differences in both cusp flow and polar-cap precipitation, indicating distinct system-wide responses across near-Earth space. These differences arise from the combined effects of the SFR’s coherent 3D structure. In particular, its azimuthal magnetic field redistributes magnetic energy, organizes energetic-particle transport, and helps preserve the structure’s magnetic flux as it traverses the magnetosheath. The surviving southward magnetic flux sustains low-latitude reconnection and the resulting cusp response.

Case 4 is constructed from a virtual-spacecraft time series sampled along a central crossing of the SFR ($y' = 0$), which traverses the structure’s longest chord and captures its strongest axial-field signature. A spacecraft crossing with a nonzero impact parameter ($y' \neq 0$) would sample a shorter interval, causing the resulting 1D driver to underestimate the SFR’s size and magnetic flux. Such a driver would likely produce weaker interaction and precipitation than reality, further increasing its discrepancy relative to the fully 3D response. The differences reported here therefore provide a conservative estimate of the limitations of 1D drivers derived from single-point observations.

As an example of a broader class of coherent 3D solar-wind structures, the SFR illustrates why their geospace impacts cannot always be inferred from 1D representations alone. However, the present comparison is limited to ~10 $R_E$-scale structures that fit within the magnetosheath (Li et al. 2025a) and would typically appear as only ~3-min signatures at L1. Much larger structures, such as ~300 $R_E$-scale SFRs producing hour-long L1 signatures, exceed the scale of the magnetosphere and may interact with it differently in all aspects. The differences in the global deformation, the effect of impact location, and the effect of erosion, need to be examined with observation and modeling. In that regime, non-helical FT and 1D representations may sustain low-latitude reconnection for longer periods, potentially leading to different conclusions regarding their corresponding magnetospheric responses. A broader parameter survey, particularly these across structure sizes and orientations, is therefore needed to determine when fully 3D properties become essential and to quantify the differences among these representations (e.g., Park et al. 2018).

Taken together, our findings motivate upstream specifications that capture 3D structure rather than relying solely on single-point time series. This conclusion is consistent with earlier work using simpler drivers (Burkholder et al. 2020) and should become increasingly testable through coordinated observations from ACE and Wind and missions such as the Interstellar Mapping and Acceleration Probe (IMAP; McComas et al. 2018) and SWFO-L1 (Azeem, 2024). More broadly, the results demonstrate the sensitivity of the coupled geospace system: relatively small differences in dayside interactions can propagate through reconnection, current systems, and wave-particle interactions to produce divergent global responses. Accurately representing mesoscale solar-wind structures is therefore important for understanding magnetosphere-ionosphere-thermosphere coupling and improving the fidelity of space-weather predictions.

## Acknowledgments

We acknowledge support from NASA awards 80NSSC21K1691, 80NSSC25K7683, 80NSSC23K0086, 80NSSC23K0896, and 80NSSC22K1012. We acknowledge GEM project 2611256, 2618300, 2629789, 2629790, and EES2606163.

## Open Research

The model results are available on zenodo [Li 2026].